\documentclass[aps,prl,superscriptaddress,notitlepage,twocolumn,longbibliography,10pt]{revtex4-2}

\usepackage{amsmath,amssymb,amsthm,bm}
\usepackage{graphicx}
\usepackage[colorinlistoftodos]{todonotes}
\usepackage[inline]{enumitem}
\definecolor{darkblue}{rgb}{0.1,0.2,0.6}
\definecolor{darkred}{rgb}{0.8,0.1,0.2}
\definecolor{crimson}{RGB}{164,16,52}
\definecolor{darkgreen}{rgb}{0.31,0.62,0.24}
\usepackage[colorlinks=true, allcolors=crimson]{hyperref}
\usepackage{diagbox}
\usepackage{epigraph}
\usepackage{float}
\usepackage{multirow}
\usepackage{tikz}
\usepackage{mathtools}
\usepackage{braket}
\usepackage{soul} 
\usepackage[all]{xy}
\usepackage{lipsum}
\usepackage[export]{adjustbox}

\usepackage{bbm}

\newcommand{\Rom}[1]{\uppercase\expandafter{\romannumeral#1}}

\newcommand{\ex}[1]{\left\langle #1 \right\rangle}

\newcommand{\bs}{\boldsymbol}

\makeatletter
\renewcommand*\env@matrix[1][*\c@MaxMatrixCols c]{%
	\hskip -\arraycolsep
	\let\@ifnextchar\new@ifnextchar
	\array{#1}}
\makeatother

\newtheorem*{claim*}{Claim}

\usepackage[normalem]{ulem}

\definecolor{darkred}{rgb}{0.8,0.1,0.2}

\newcommand*{\ShortSecTitle}[1]{\textit{#1} ---}

\begin{document}
\title{Continuously Tunable Exponents at Criticality via Anisotropic Scaling}
\author{Yanting Cheng}
\affiliation{Institute of Theoretical Physics and Department of Physics, University of Science and Technology Beijing, Beijing 100083, China}
\author{Shang Liu}
\email{sliu.phys@gmail.com}
\affiliation{Institute of Physics,
Chinese Academy of Sciences, Beijing 100910, China}

\begin{abstract}

Scaling exponents of correlation functions in (quantum) critical systems encode universal information irrespective of the microscopic details. These exponents may be extracted by \emph{isotropically} enlarging all infrared length scales in the correlation function, including the operator distances and the linear sizes of the system. In this work, we curiously ask what will happen if we instead take an \emph{anisotropic} scaling scheme. For instance, we may scale the $x$-direction system size and the operator distance in one way, while scale the $y$-direction system size in another way. By studying three concrete examples, including free Dirac fermions, the free scalar field, and the interacting $O(N)$ model in the large-$N$ limit, we show that continuously tunable scaling exponents can arise under such anisotropic scaling schemes. Remarkably, in all these examples, the resulting exponents coincide with those of their noninteger-dimensional counterparts, including the Wilson-Fisher critical exponents in the large-$N$ limit. We explain the mechanism underlying these observations and argue that such an exact correspondence is unlikely to hold generically.
\end{abstract}

\maketitle
\begin{figure}
    \centering
    \includegraphics{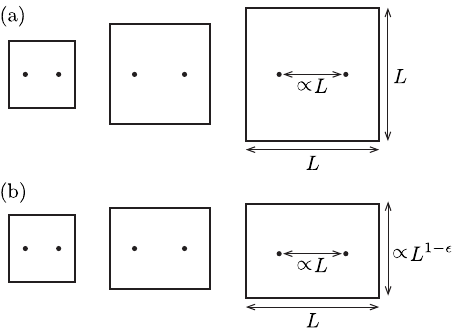}
    \caption{(a) Isotropic and (b) anisotropic scaling. The two dots represent insertions of local operators. }
    \label{fig:ASIllustration}
\end{figure}

\ShortSecTitle{Introduction}
Critical exponents are among the most fundamental quantities characterizing continuous phase transitions, encoding universal information about critical systems irrespective of their microscopic details \cite{CardyBook,SachdevQPTBook}. These exponents are encoded in the scaling dimensions of local operators, which govern the scaling behavior of correlation functions.
A convenient way to extract the scaling dimensions in a scale-invariant critical system is to examine two-point correlation functions in a finite geometry while \emph{isotropically} increasing all infrared length scales, including the operator separation and the linear sizes of the system~\cite{PrivmanFisher1984,CardyFSS1988}; see Fig.\,\ref{fig:ASIllustration}a. Such finite-size scaling methods are particularly useful in numerical simulations and experiments (e.g. Refs.\,\onlinecite{Evertz1996ClassicalXYFSS,Sandvik2007DQCP,Sathe2026Annealing,Teza2026Annealing,Sun2026CFTSpectrum}), where the accessible system sizes are usually finite. 
In this work, we curiously ask what will happen if we instead take an \emph{anisotropic} scaling scheme: For instance, we may scale the $x$-direction system size and the operator distance in one way, while scale the $y$-direction system size in another way, as illustrated in Fig.\,\ref{fig:ASIllustration}b. How will it affect the scaling exponents of the correlation functions? 

Our work is partly inspired by previous studies of dimensional crossover~\cite{YaoPizzinoGiamarchi2023,GuoEtAl2024,PizzinoYaoGiamarchi2025,OConnorStephens1994,OConnorStephensBray1997}, where physical properties characteristic of different integer dimensions can emerge at different length or energy scales. Here, rather than characterizing the crossover, we investigate a family of asymptotic scaling limits with well-defined scaling exponents, parametrized by the $\epsilon$ in Fig.\,\ref{fig:ASIllustration}b. 
As we will show, this scaling scheme can yield continuously tunable scaling exponents differing from those in integer dimensions, even though the underlying physics does not necessarily go beyond the integer-dimensional critical theories.

Closely related scaling schemes were previously investigated by Leung \cite{Leung1991} and, more systematically, by Caracciolo \textit{et al.} \cite{CaraccioloEtAl2003}, motivated by the problem of extracting critical exponents in intrinsically anisotropic systems. These studies demonstrated that incorrect choices of system size scaling can give rise to effective exponents that differ from those characterizing the bulk critical behavior. The specific models, observables, and motivation of our work are all different: Here, we deliberately employ anisotropic scaling to explore the emergence of continuously tunable exponents in local correlation functions of intrinsically isotropic critical systems.


Through several representative examples, including free Dirac fermions, free scalar fields, and the interacting $O(N)$ model in the large-$N$ limit, we demonstrate how continuously tunable scaling exponents can arise under anisotropic scaling. Remarkably, in the examples considered with periodic boundary conditions, the resulting exponents coincide with those of their noninteger-dimensional counterparts, including the Wilson-Fisher (WF) critical exponents in the large-$N$ limit. We explain these observations in terms of dimensional reduction and argue that such a correspondence need not hold generically. We also briefly outline a modified model that may reproduce aspects of noninteger-dimensional critical behavior at finite $N$, leaving its detailed investigation to future work. We note that in conventional local critical systems, continuously tunable bulk critical exponents are rare as they generally require exactly marginal perturbations \cite{Ginsparg1988}. One way to circumvent this difficulty is to introduce long-range interactions \cite{FisherMaNickel1972,Sak1973,BehanEtAl2017}; see also the related setting of power-law-decaying boundary perturbations \cite{Igloi1993UnusualCriticalReview,Liu2025DeepBdry}. 
Our anisotropic scaling scheme offers a different route to continuously tunable scaling exponents while preserving locality and homogeneity. 

\ShortSecTitle{Dirac Fermion Example}
Our first example is based on (2+1)D Dirac fermions which can be experimentally realized by graphene. The Euclidean action of the theory is 
\begin{align}
    S=\int d^3x ~\bar\psi\gamma^\mu\partial_\mu\psi,  
\end{align}
where $x=(x^\mu)$ contains both the spatial ($\mu=1,2$) and imaginary time ($\mu=3$) coordinates, $\psi(x)$ is a four-component fermion field, the Euclidean metric is $\delta_{\mu\nu}$ so that there is no difference between upper and lower indices, and the gamma matrices $\gamma^\mu$ satisfy $\{ \gamma^\mu,\gamma^\nu \}=2\delta^{\mu\nu}$. We take the space manifold to be an $L_1\times L_2$ rectangular with periodic boundary condition (PBC), and consider the following anisotropic scaling: 
\begin{align}
    L_1=L,\quad L_2=a^\epsilon L^{1-\epsilon},\quad 0< \epsilon<1.  
\end{align}
Let $G_{ij}(x):=\ex{\psi_i(x)\bar\psi_j(0)}$ be the fermion two-point correlation function at zero temperature (equivalently, the $x^3$ direction is infinite). We would like to ask how does $G(x=s L \bs e_1)$ scales as $L\rightarrow \infty$, where $s$ is a fixed constant in the range $0<s<1$ and $\bs e_1$ is the unit vector in the $x^1$ direction. 

$G(x)$ can be expressed as the following Fourier transform: 
\begin{align}
    G(x)=\int_{-\infty}^\infty\frac{dp_3}{2\pi}\frac{1}{L_1L_2}\sum_{p_1,p_2}\frac{-i\gamma^\mu p_\mu}{p^2}e^{ip\cdot x}, 
\end{align}
where $p_j=2\pi n_j/L_j$ for $j=1,2$ and $n_1,n_2\in\mathbb{Z}$. To figure out the scaling of $G(sL\bs e_1)$, it is helpful to recast the summations and integral into a dimensionless form. Rewriting $p_\mu$ in terms of $n_1$, $n_2$, and $v_3:=p_3L/(2\pi)$, we get 
\begin{align}
    G(sL\bs e_1)=\frac{1}{a^\epsilon L^{2-\epsilon}}A((L/a)^\epsilon), 
    \label{eq:FreeFermionCorrelatorExpression}
\end{align}
where the dimensionless function $A(\cdot)$ is given by
\begin{align}
    A((L/a)^\epsilon)=\int\frac{dv_3}{2\pi}\sum_{n_1,n_2}\frac{-i\gamma^1 n_1 e^{i(2\pi s)n_1}}{n_1^2+(L/a)^{2\epsilon}n_2^2+v_3^2}. 
    \label{eq:FreeFermionDimlessCoeff}
\end{align}
Note that the $\gamma^2$ and $\gamma^3$ terms do not contribute to $f$ and thus have been dropped. In the large-$L$ limit, $(L/a)^\epsilon\rightarrow\infty$ and only the $n_2=0$ term in Eq.\,\ref{eq:FreeFermionDimlessCoeff} survives. Thanks to the oscillatory exponential factor, the remaining summation and integral in $A(\infty)$ converges to a finite and nonzero number: 
\begin{align}
    A(\infty)=\int \frac{dv_3}{2\pi}\sum_{n_1}\frac{-i\gamma^1 n_1 e^{i(2\pi s)n_1}}{n_1^2+v_3^2}=\frac{1}{2}\gamma^1\cot{(\pi s)}
\end{align}
We therefore conclude by Eq.\,\ref{eq:FreeFermionCorrelatorExpression} that $G(sL\bs e_1)$ scales as $1/L^{2-\epsilon}$. Interestingly, this scaling is exactly what one would expect for Dirac fermions in $3-\epsilon$ spacetime dimensions. 

Physically, in the IR limit $L\rightarrow\infty$, the spacetime becomes quasi-(1+1)D, with a relatively very thin $x_2$ direction, so that only its lowest momentum mode $n_2=0$ contributes. Our calculation also reveals the crucial role of PBC in the $x_2$ direction: If we instead impose the antiperiodic boundary condition (APBC) along $x_2$, $|n_2|_{\rm min}=1/2$ implies $A(\infty)\rightarrow 0$, and the above scaling will no longer hold. In this case, $|p_2|_{\rm min}=\pi/L_2$ will serve as an effective mass, leading to a super-polynomial decaying factor $\exp(-sL|p_2|_{\rm min})$ in $G(sL\bs e_1)$. 

\ShortSecTitle{Free Scalar Example}
We will next consider an example based on the 4D free scalar theory with the action
\begin{align}
    S=\int d^4x~ \frac{1}{2}(\partial_\mu \phi_0)^2. 
    \label{eq:FreeBosonAction}
\end{align}
Here, $\phi_0(x)$ is a real scalar field, whose subscript ``0'' is an indicator of the ``bare'' field, to be distinguished with a rescaled field in our later RG analysis. All four spacetime dimensions are Euclidean and the boson mass has been set to zero. For the sake of simplicity, we suppose the spacetime to be infinite in the first three directions and finite periodic only in the $x_4$ direction, of the size $L_4=a^{\epsilon} L^{1-\epsilon}$. Let $G(x)=\ex{\phi_0(x)\phi_0(0)}$ be the two-point correlator of $\phi_0$. We would like to inspect the scaling behavior of $G(L\bs e_1)$ in the large $L$ limit. Hence, the anisotropy of scaling in this example is between the operator distance $L$ and the system size $L_4$ along a perpendicular direction. 

The $\phi_0$ propagator in the momentum space is simply $1/p^2$. The first three momentum components $p_{1,2,3}$ take continuous values and $p_4\in (2\pi/L_4)\mathbb{Z}$. The Fourier transform can be done exactly and we find
\begin{align}
    G(L\bs e_1)=\frac{1}{4\pi L_4 L}\left(\frac{e^{2\pi L/L_4}+1}{e^{2\pi L/L_4}-1}\right). 
\end{align}
Suppose $0<\epsilon <1$, implying $L\gg L_4$ in the large $L$ limit. We then have
\begin{align}
    G(L\bs e_1)\rightarrow \frac{1}{4\pi L_4 L}=\frac{1}{4\pi a^{\epsilon}L^{2-\epsilon}}. 
    \label{eq:FreeBosonPBCGScaling}
\end{align}
The $1/L^{2-\epsilon}$ scaling is exactly what one would expect for a free massless scalar in $4-\epsilon$ spacetime dimensions. 

In contrast, if we take the APBC in the 4th direction, $p_4=2\pi(n_4+1/2)/L_4$ with $n_4\in\mathbb{Z}$. Exact Fourier transform gives 
\begin{align}
    G(L\bs e_1)=\frac{1}{2\pi L_4 L}\left(\frac{e^{\pi L/L_4}}{e^{2\pi L/L_4}-1}\right)\rightarrow  \frac{e^{-\pi L/L_4}}{2\pi L_4 L}. 
\end{align}
We see that the correlation function decays faster than polynomial as $L\rightarrow\infty$. 

These results may be understood in the same way as in the free fermion example. In the large-$L$ limit, $L\gg L_4$ and we only need to consider the lowest (in magnitude) momentum modes along the $x_4$ direction. With the PBC, retaining only the $p_4=0$ mode exactly recovers the asymptotic expression in Eq.\,\ref{eq:FreeBosonPBCGScaling}. With the APBC, the $|p_4|_{\rm min}=\pi/L_4$ serves as an effective mass leading to the decay factor $\exp(-|p_4|_{\rm min} L)=\exp(-\pi L/L_4)$. 


\ShortSecTitle{An RG perspective}
The reduction to the lowest momentum modes along the shorter direction in the previous two examples can be formalized from an RG perspective. Although this perspective offers little additional insight into free field theories, it may prove useful when considering interaction effects. We therefore briefly illustrate it below using the free boson example. 

There are two length scales (or equivalently, energy scales) in this problem, $a$ and $L$, and we care about the limit $L/a\rightarrow\infty$. The 4-th component of the momentum, $p_4=2\pi n/L_4$ with $n\in\mathbb{Z}$, implicitly has a dependence on the short length scale $a$. It will be convenient for us to rescale the 4-th spacetime coordinate so that this $a$ dependence is transferred to a coupling constant. Denote by $\mu:=\pi/L$ and $\Lambda:=\pi/a$ the IR and UV energy scales, respectively. We define a rescaled coordinate $\tau$ by 
\begin{align}
    x_4=(\mu/\Lambda)^\epsilon \tau=(a/L)^\epsilon \tau, 
\end{align}
 and a rescaled field $\phi$ by
\begin{align}
    \phi_0(x_\mu)=(\Lambda/\mu)^{\epsilon/2}\phi(x_i,\tau).\quad (i=1,2,3)
\end{align}
The periodicity of $\tau$ is $L_\tau=(L/a)^\epsilon L_4=L$. The momentum $p_\tau$ conjugate to $\tau$ is therefore $2\pi n/L$ and no longer depends on $\Lambda$. The action can be recast to the following form:  
\begin{align}
    S=\int d^3xd\tau~\frac{1}{2}\left[ (\partial_i\phi)^2+\alpha_0(\Lambda/\mu)^{2\epsilon}(\partial_\tau \phi)^2 \right], 
\end{align}
where $i=1,2,3$ is implicitly summed over, and we have added a coupling constant $\alpha_0$ which actually equals to $1$. 
We may now introduce a renormalized coupling $\alpha_R=\alpha_0(\Lambda/\mu)^{2\epsilon}$ which flows to infinity in the IR limit $\mu/\Lambda\rightarrow0$. Correlation functions of $\phi$, when written in terms of $\alpha_R$, should have no dependence on the UV energy scale $\Lambda$. It follows by power-counting that $\ex{\phi(L\bs e_1)\phi(0)}=f(\alpha_R)/L^2$ for some function $f$. Provided that $f(\infty)$ is finite and nonzero, which is a nontrivial assumption but is true in the PBC case, we can conclude that $\ex{\phi(L\bs e_1)\phi(0)}$ scales as $1/L^2$ in the IR limit. This further implies that $G(L\bs e_1)=\ex{\phi_0(L\bs e_1)\phi_0(0)}\propto L^{-(2-\epsilon)}$. This prediction fails when we have the APBC in the 4th direction, because in this case $f(\infty)=0$. 

\ShortSecTitle{Effect of Interaction}
We have thus far only studied free field theories. A natural next step is to consider interacting systems. 
To this end, we will consider the four-dimensional $O(N)$ symmetric $\phi^4$ theory in the large-$N$ limit \cite{ZinnJustinLargeN}. Let $\vec\phi_0:=(\phi_{0,1},\phi_{0,2},\cdots,\phi_{0,N})$ be the $O(N)$ vector field. The Euclidean action of the theory reads
\begin{align}
    S=\int d^4 x\left[ \frac{1}{2}(\partial_\mu \phi_{0,l})^2+\frac{1}{2}r\phi_0^2+\frac{1}{4!N}u(\phi_0^2)^2 \right],
\end{align}
where subscripts $\mu$ and $l=1,2,\cdots,N$ in the first term are both implicitly summed over, and $\phi_0^2:=\sum_l\phi_{0,l}^2$. We will again set the first three spacetime dimensions as infinite, and let the 4th direction be finite periodic with length $L_4$. We choose $L_4=a^\epsilon L^{1-\epsilon}$ with $0<\epsilon<1$, and will be interested in two-point correlation functions with the operator separation $L\bs e_1$. As a key distinction from non-interacting systems, in the presence of interaction, the Wick's theorem no longer holds and there is no simple way to derive the correlation functions of composite fields from those of the ``elementary'' fields. In other words, a strongly interacting critical point has multiple independent critical exponents. Therefore, in the following, we will consider two different correlation functions: that of the vector field, 
\begin{align}
    G_{V,ll'}(L\bs e_1):=\ex{\phi_{0,l}(L\bs e_1)\phi_{0,l'}(0)}, 
\end{align}
and that of the singlet field $\phi_0^2:=\sum_l\phi_{0,l}^2$, 
\begin{align}
    G_S(L\bs e_1)=\ex{\phi_0^2(L\bs e_1)\phi_0^2(0)}_c.  
\end{align}
The subscript $c$ stands for connected correlation function. 

What value of the coupling $r$ should we take? For each \emph{fixed} finite $L_4$, the system is quasi-3D and has a critical point in the 3D $O(N)$ universality class. Denote the corresponding critical coupling by $r_{c,{\rm 3D}}$. We propose to tune $r$ to this $L_4$-dependent $r_{c,{\rm 3D}}$ in our anisotropic scaling scheme. It is possible to explicitly compute $r_{c,{\rm 3D}}$ in the large-$N$ limit: If we take the exponential UV cutoff, which is equivalent to multiplying the $p^2$ term in the momentum-space Lagrangian by $\exp(p^2/\Lambda^2)$, we have
\begin{align}
    r_{c,{\rm 3D}}=-\frac{u\Lambda^2}{96\pi^2}-\frac{u}{72L_4^2}\left( \sum_{n=1}^\infty\frac{1-e^{-n^2L_4^2\Lambda^2/4}}{n^2} \right). 
\end{align}
This expression will not be used in our analysis below; we print it just to demonstrate its $L_4$-dependence. 

First consider the correlator $G_V(L\bs e_1)$. At the critical point $r_{c,{\rm 3D}}$ and in the infinite-$N$ limit, the momentum-space propagator of $\phi_0$ is simply $1/p^2$ times the identity matrix (equivalently, $\delta_{ll'}$) -- same as the free theory. Therefore, by our previous result,  
\begin{align}
    G_{V,ll'}(L\bs e_1)\rightarrow \frac{\delta_{ll'}}{4\pi a^{\epsilon}L^{2-\epsilon}}. 
    \label{eq:LargeNVectorScaling}
\end{align}

\begin{figure}
    \centering
    \includegraphics{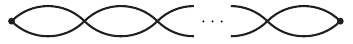}
    \caption{Bubble chain diagrams for computing the singlet two-point function. }
    \label{fig:BubbleChains}
\end{figure}

Next consider the singlet two-point function $G_S(L\bs e_1)$. To the leading order in $N$, this correlator can be computed by resumming the bubble chain diagrams in Fig.\,\ref{fig:BubbleChains}. Explicitly, we can write 
\begin{align}
    \ex{\phi_0^2(L\bs e_1)\phi_0^2(0)}_c=\int\frac{d^3p}{(2\pi)^3}\frac{1}{L_4}\sum_{p_4}D_2(p)e^{ip_1L}. 
    \label{eq:Singlet2ptFuncFourierTransExpression}
\end{align}
where $D_2(p)$ has the form 
\begin{align}
    D_2(p)={\rm const.} -\frac{72N/u^2}{(6/u)+B(p)}. 
\end{align}
The additive constant is unimportant for us as its Fourier transform is just a delta function, while $B(p)$ is the bubble diagram given by
\begin{align}
    B(p)=\int\frac{d^3k}{(2\pi)^3}\frac{1}{L_4}\sum_{k_4} D(k)D(k+p), 
\end{align}
with
\begin{align}
    D(k)=\frac{\exp(-k^2/\Lambda^2)}{k^2}
\end{align}
being the UV-regularized $\phi_0$ propagator. 
Is the correlation function still dominated by the lowest momentum mode along the $x_4$ direction, so that we can set both $p_4$ and $k_4$ to zero in the calculation? We believe the answer is yes, and a detailed argument is given in the Supplemental Material. This greatly simplifies the calculation. Retaining only the $k_4=0$ mode, and representing the three continuous momentum components by the bold symbol $\bs p=(p_1,p_2,p_3)$, $B(p)$ with $p_4=0$ can be computed as 
\begin{align}
    B(p)\approx\frac{1}{L_4}\int\frac{d^3k}{(2\pi)^3}\frac{1}{\bs k^2(\bs p+\bs k)^2}\propto 1/(L_4|\bs p|). 
\end{align}
We have ignored the exponential UV cutoff because (1) the integral converges even without a cutoff, and (2) the relevant momentum scale $|\bs p|\sim 1/L$ is much smaller than $\Lambda$. Plugging this result into $D_2(p)$, we see that for $|\bs p|\sim 1/L$, we can ignore the constant $(6/u)$ in the denominator. We therefore have
\begin{align}
    G_S(L\bs e_1)\sim\int\frac{d^3p}{(2\pi)^3}
|\boldsymbol p|e^{ip_1L}\sim 1/L^4. 
\end{align}
The above integral does not converge in the conventional sense, but indeed evaluates to a cutoff-independent finite number if properly regularized, e.g. by adding $e^{-\eta |\bs p|}$ with $\eta\rightarrow 0+$. If we keep track of all the constant factors, the more complete result is 
\begin{align}
    G_S(L\bs e_1)\rightarrow \frac{576N}{\pi^2 u^2L^4}. 
    \label{eq:LargeNSingletScaling}
\end{align}
If we were considering the non-interacting theory, $G_S(L\bs e_1)$ would scale as $1/L^{2-2\epsilon}$, differing from the above result. This difference manifests the effect of interaction. 

Interestingly, the scaling exponents of the vector and singlet correlation functions in Eq.\,\ref{eq:LargeNVectorScaling} and \ref{eq:LargeNSingletScaling} match with those in the $(4-\epsilon)$-dimensional large-$N$ WF critical point \cite{ZinnJustinLargeN}. One might then wonder whether this correspondence can be extended to finite values of $N$ as well. We think this is unlikely, for the following reason: One could try examine the RG flow of our model in the limit of small $\epsilon$, by extending the approach in the previous section. Once again, the renormalized coefficient of the $(\partial_\tau \phi)^2$ term undergoes a runaway RG flow. At least up to the 1-loop order, nothing can stop this flow. Therefore, it seems unlikely that the theory has a perturbative RG fixed point controlled by the small $\epsilon$, in contrast to the situation in the WF theory \cite{WilsonFisher1972,WilsonKogut1974RGReview}. However, this consideration inspires another intriguing possibility: If we demand the \emph{bare} coefficient of the $(\partial_4\phi_0)^2$ term be $\alpha_0\propto \mu^{2\epsilon}$, where $\mu\propto 1/L$ is the IR energy scale, then the runaway RG flow is cancelled and there might be a perturbative fixed point analogous to the WF fixed point. A detailed analysis of this new proposal will be given in a follow-up work. 

\ShortSecTitle{Conclusion} 
To summarize, by studying three solvable examples, we showed that anisotropic scaling can lead to continuously tunable scaling exponents of correlation functions in critical systems. Interestingly, in all the examples we considered, the exponents match with those in their noninteger-dimensional counterparts, including the large-$N$ WF critical exponents. However, we argue that this exact correspondence is unlikely to hold for $O(N)$ models with finite $N$, leaving further investigations of this problem to future work. It remains open whether an exact realization of noninteger-dimensional WF critical exponents is possible in physical systems. Another interesting direction is to explore whether the continuously tunable scaling exponents found in this work can also manifest themselves in nonequilibrium observables, for instance, through a generalization of Kibble-Zurek scaling \cite{Sandvik2011PRB,Ettore2023PRB,Lukin2019KZ,Hanteng_PRL}, potentially providing an alternative route to their experimental observation. 

\ShortSecTitle{Acknowledgments}
AI has been used to check and refine our argument in the Supplemental Material. We appreciate valuable discussions with Ruochen Ma, Mingru Yang, and Liujun Zou. This project was inspired by a talk of T. Giamarchi at the Frontiers of Cold Atom Physics conference in 2025, and we would like to thank the organizers for the opportunity. 
Y. C. is supported by NSFC Grant No. 12674328. S. L. acknowledges support from the Chinese Academy of Sciences (CAS) under Grant No. YSBR-150 and a startup fund from the Institute of Physics, CAS. 

\bibliography{Bib_Refs.bib}

\appendix
\section{Supplemental Material}
\ShortSecTitle{Scaling of the Singlet Correlator}
The goal of this appendix section is to determine the scaling of the singlet two-point function in Eq.\,\ref{eq:Singlet2ptFuncFourierTransExpression}. We are not aiming at absolute mathematical rigor, but hope the argument below suffices to derive the correct result. 

We will use the bold symbol $\bs p:=(p_1,p_2,p_3)$ to represent the momentum in the first three directions. $\bs p$ takes continuous values, while $p_4=2\pi n_4/L_4$ with $n_4\in\mathbb Z$. 
The leading algebraic decay of the correlation function at large separation $L$ is governed by the nonanalytic small-momentum behavior of $D_2(p)$, with a characteristic momentum scale $|\bs p|\sim 1/L$. The reason for $|\bs p|\sim 1/L$ instead of just $p_1\sim 1/L$ is the $O(3)$ rotation symmetry among the first three directions. This symmetry allows us to perform the angular integration first: 
\begin{align}
    &\int d^3p~D_2(|\bs p|,p_4)e^{ip_1 L}\nonumber\\
    =&\frac{4\pi}{L}\int_0^\infty d|\bs p|~D_2(|\bs p|,p_4)|\bs p|\sin(|\bs p|L),  
\end{align}
where the momentum scale $|\bs p|\sim 1/L$ naturally emerges. In the following, we analyze separately the contributions from different values of $n_4$.


First consider the case $n_4\neq 0$. Let $t=|\bs p|L_4/(2\pi)$. When $|\bs p|\sim 1/L$, $t\sim (a/L)^\epsilon$ is a small number. We would like to show that $B(p)$ admits a Taylor expansion of the following form
\begin{align}
    B(p)=b_{n_4,0}+\sum_{j=1}^\infty b_{n_4,j}t^{2j}, 
    \label{eq:BubbleExpansion}
\end{align}
where \(b_{n_4,0}\sim\log(\Lambda L_4)\), while the higher-order coefficients approach finite values as \(L_4\to\infty\). The derivation is as follows: (1) If we set $\bs p=0$, the $d^3k$ integral in $B(p)$ converges, but the subsequent summation over $k_4$ is logarithmic divergent by power-counting. This leads to $b_{n_4,0}\sim\log(\Lambda L_4)$. (2) The easiest way to see the finiteness of higher-order coefficients is to expand the integrand/summand of $B(p)-b_{n_4,0}$ in power series of $\bs p$ \emph{with the cutoff removed}. The resulting integral and summation in each term converges by power-counting. (3) We still need to show that adding back the exponential cutoff will not produce additional nonanalytic terms in the expansion. One possible approach is to rewrite the expression of $B(p)$ using Schwinger parameters. That is, substituting $e^{-k^2/\Lambda^2}/k^2=\int_{\Lambda^{-2}}^\infty ds~e^{-sk^2}$ and similar for $e^{-(k+p)^2/\Lambda^2}/(k+p)^2$. Performing the $d^3k$ integral, the resulting expression can be expanded in power series of $|\bs p|^2$. It is then rather simple to see that the effect of the cutoff is just slightly reducing the magnitude of each $b_{n_4,j}$ with $j\geq 1$. Given this expansion of $B(p)$, we can also expand $D_2(p)$ into a power series of $t^2$. Under Fourier transform, these all become contact terms and will not contribute to our correlation function. Strictly speaking, this type of Taylor expansion argument will miss some ``non-perturbative contributions'': Recall that since $|\bs p|\sim 1/L$, $t\sim (a/L)^\epsilon$ is small, and we can regard $\gamma:=(a/L)^{\epsilon}$ as the small parameter controlling our ``perturbative'' expansion. Nonperturbative contributions to real-space correlator of the form $\exp(-c/\gamma)$ has trivial Taylor expansion and are therefore missed by this analysis. However, as long as the constant $c$ is positive, the term decays faster than any polynomial and is therefore unimportant for our purpose. $c<0$ is unlikely because the correlation function should not blow up. 

Next consider $n_4=0$. The contribution of the internal zero mode $k_4=0$ to $B(p)$ is proportional $1/(|\bs p|L_4)$ for large $L$. The nonzero internal modes $k_4\neq 0$ can be analyzed in a similar way as the previous $n_4\neq 0$ case and gives an $O(\log(L_4\Lambda))$ contribution. 
For \(|\bs p|\sim1/L\), the first term grows as \(L/L_4=(L/a)^\epsilon\) and hence dominates over both the logarithmic contribution and the constant \(6/u\) in the denominator of \(D_2(p)\). The leading nonanalytic contribution to \(D_2(p)\) is therefore $\sim L_4|\bs p|$. It follows that 
\begin{align}
\left\langle
\phi_0^2(L\boldsymbol e_1)\phi_0^2(0)
\right\rangle_c
\sim\int\frac{d^3p}{(2\pi)^3}
|\boldsymbol p|e^{ip_1L}\sim 1/L^4. 
\end{align}

\end{document}